\documentclass[aps,pra,reprint,superscriptaddress,amsmath,amssymb]{revtex4-2}

\usepackage{graphicx}
\usepackage{siunitx}
\usepackage{braket}
\usepackage[colorlinks=true,allcolors=blue]{hyperref}
\usepackage{xcolor}

\begin{document}

\title{Thermodynamic limits of a quasi-polynomial quantum algorithm for integral and module lattices}

\author{R. Riedinger}
\email{ralf.riedinger@uni-hamburg.de}
\affiliation{Institut f\"ur Quantenphysik und Zentrum f\"ur Optische Quantentechnologien, Universit\"at Hamburg, 22761 Hamburg, Germany}
\affiliation{The Hamburg Centre for Ultrafast Imaging, 22761 Hamburg, Germany}

\date{\today}

\begin{abstract}
Quantum algorithms with quasi-polynomial running time for integral and module lattices, which underlie post-quantum schemes such as ML-KEM, were recently presented in a manuscript by Anthropic, whose authors describe the resource requirements as galactic. However, asymptotic complexity does not settle whether an algorithm can be executed physically.
Here, we quantify the thermodynamic cost of the algorithm as published, per computation of the hidden subgroup, and compare it with the resources inside the cosmic event horizon until star formation ceases, in about $10^{14}$~years.
Each qubit of the algorithm must be initialized and operated, which requires at least $k_BT\ln2$ of work, and the registers consumed by the algorithm carry an entropy that must be either erased or kept. This cost exceeds the cosmic energy budget from a lattice rank $m\approx86$ for a bath at the temperature of the cosmic microwave background, and from $m\approx210$ at the de~Sitter temperature of the cosmic horizon, where the entropy also exceeds the horizon entropy.
In addition, as the class states are prepared independently, a quantum speed limit is exceeded from $m=246$.
As the algorithm outperforms the best known classical heuristic only from $m\approx6000$, it is thermodynamically impossible to execute it in our universe at any rank where it provides an advantage, unless the number of levels in its central series is at least cut in half. Thus, the published quasi-polynomial algorithm does not impact the practical security of post-quantum cryptography. 
\end{abstract}

\maketitle

Quantum and classical computers are systems governed by the laws of physics, which fundamentally limit their capacity to execute algorithms: irreversible operations dissipate at least $k_BT\ln2$ per erased bit~\cite{landauer_irreversibility_1961,bennett_thermodynamics_1982}, and a system with average energy $E$ above its ground state needs at least a time $\pi\hbar/2E$ to evolve into an orthogonal state~\cite{margolus_maximum_1998}, or $\pi\hbar/2\Delta E$ for an energy spread $\Delta E$~\cite{mandelstam_uncertainty_1945}, which bounds the number of operations per unit of energy and time~\cite{lloyd_ultimate_2000,margolus_maximum_1998}. Applied to the universe as a whole, these bounds limit the computation performed since the big bang to about $10^{120}$ operations~\cite{lloyd_computational_2002}, and in an accelerating universe the total future information processing of any observer is finite~\cite{krauss_universal_2004}. Reversible (quantum) computation evades the Landauer bound for its logical operations, which remains relevant only for the initialization and measurement of its qubits~\cite{bennett_thermodynamics_1982,taranto_landauer_2023,meier_energy_2025}.
The operational speed may be limited by quantum speed limits~\cite{mandelstam_uncertainty_1945,margolus_maximum_1998}, which apply only to evolutions between distinguishable states, and hence depend on the specific implementation.
For quantum search, following an earlier thermodynamic comparison with its classical version~\cite{perlner_thermodynamic_2017}, a spectral analysis showed that finding one of $2^n$ elements within time $t$ and with probability $P_s$ requires work $W$ with $Wt\geq\hbar\sqrt{2^nP_s-1}$~\cite{riedinger_thermodynamic_2026}. Applied to all matter-energy within the cosmic event horizon, it implies that keys longer than $831$~bits cannot be recovered deterministically by quantum search before star formation ceases. Such spectral bounds are more fundamental, as they hold for any implementation.

Asymptotic complexity, in contrast, states how the cost of an algorithm scales, but not whether it can be executed at all. Quantum algorithms with quasi-polynomial running time for integral lattices and for module lattices over power-of-two cyclotomic rings are a recent example, presented in a manuscript by Anthropic~\cite{anthropic_galactic_2026}. They imply an asymptotic quantum attack on module learning with errors (Module-LWE), the hardness assumption of ML-KEM~\cite{nist_fips203_2024}, for parameter families that extend the ML-KEM parameter sets to growing ring degree~\cite{anthropic_galactic_2026,nist_fips203_2024}. The authors, as well as independent experts~\cite{cirg_initial_2026}, describe the algorithms as ``galactic'' and point out that they are not practical for the parameter sets of ML-KEM~\cite{anthropic_galactic_2026}. This leaves open whether they are executable in principle at any problem size where they outperform known methods.

Here, we show that the published algorithms are not possible to run within the $10^{14}$~years until star formation is expected to cease. We apply universal limits of computation~\cite{landauer_irreversibility_1961, lloyd_computational_2002, krauss_universal_2004, riedinger_thermodynamic_2026} to this algorithm, regarding qubit erasures and quantum state evolution speed limits based on the parameter tables of Ref.~\cite{anthropic_galactic_2026}. First, every initialized qubit requires at least $k_BT\ln2$ of work, and the entropy of the consumed registers can neither be erased nor kept within cosmic limits. Second, as each class state is prepared independently, in an initialized register that evolves into an orthogonal state, a quantum speed limit applies to every copy, and the required work exceeds the cosmic budget at every rank where the algorithm provides an advantage over known algorithms. Finally, we estimate how much the construction would have to improve to become executable in principle.

\begin{figure}[tb]
\includegraphics[width=\columnwidth]{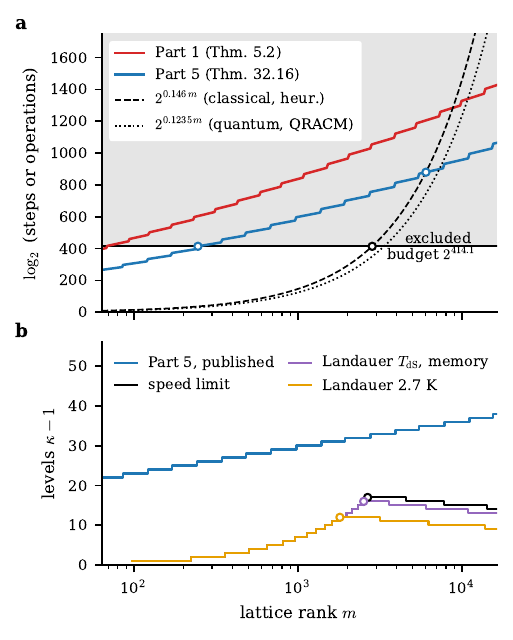}
\caption{\textbf{Cost of the quasi-polynomial lattice algorithm and the cosmic budget.} (a) Class-state copies per computation of the hidden subgroup in Ref.~\cite{anthropic_galactic_2026} versus lattice rank $m$, for the constructions of Part~1 (red, Theorem~5.2 therein) and Part~5 (blue, Eq.~(\ref{eq:copies})). Each copy requires one orthogonal evolution; for the known algorithms we count one orthogonal step per operation, which makes the comparison conservative, as each of their operations requires at least one orthogonal step, whereas each copy requires many. Steps arise from the integer number of levels $\kappa$. Horizontal line: cosmic budget of $2^{414.1}$ orthogonal steps; the shaded region above it is excluded by the speed limit, Eq.~(\ref{eq:work}), which Part~5 exceeds from $m=246$ and Part~1 from $m\approx69$. Dashed and dotted lines: known algorithms for the same problem, $2^{0.146m}$ (classical, heuristic) and $2^{0.1235m}$ (quantum, with quantum random access to classical memory, QRACM)~\cite{anthropic_galactic_2026}. Open circles: Part~5 exceeds the budget ($m=246$), the classical algorithm reaches it ($m\approx2840$), and Part~5 overtakes the classical heuristic ($m\approx6000$). (b) Number of levels $\kappa-1$ of the Part~5 construction (blue), and the largest number of levels, at the same $w=r^2+1$ states per level, for which the cost at rank $m$ would be within the budget of the speed limit (black), of the Landauer bound at $T_{\rm dS}$ and of the horizon memory (purple), and of the Landauer bound at $2.7$~K (orange), while still undercutting $2^{0.146m}$. Open circles: maxima of these curves.}
\label{fig:cost}
\end{figure}

\begin{table}[t]
\caption{Bounds on the algorithm of Ref.~\cite{anthropic_galactic_2026} (Part~5), with the lattice rank $m$ from which each is exceeded. $S\approx N_cr^2(\kappa-1)$: entropy of the consumed class-state registers; $N_c$: Eq.~(\ref{eq:copies}); budgets for $W_c=4.62\times10^{69}$~J and $t=10^{14}$~years. The Landauer bounds apply to initialization and erasure, and, via the held energy, to kept registers (Appendix~\ref{app:energy}). The speed limit assumes independent preparation of the class states.}
\label{tab:bounds}
\begin{ruledtabular}
\begin{tabular}{lccc}
Bound (registers) & required & budget & $m\gtrsim$\\
\hline
Landauer, 2.7~K (all) & $S$ bits & $2^{306.4}$ & $86$\\
Landauer, $T_{\rm dS}$ (all) & $S$ bits & $2^{406.4}$ & $208$\\
Memory (kept) & $S$ bits & $2^{407.5}$ & $212$\\
Speed limit (all) & $N_c$ steps & $2^{414.1}$ & $246$\\
\end{tabular}
\end{ruledtabular}
\end{table}

\textit{Cost structure.}---The core of the algorithm is a decoder for an integral lattice $\Lambda$ of rank $m$, which finds the lattice point within distance $1/2$ of a target~\cite{anthropic_galactic_2026}. Via an embedding into an integral lattice $J$ of rank $r=m+1$, this reduces to finding vectors of norm one, which correspond to reflections that form a subgroup $H$ of a finite $2$-group $\Gamma$ acting on $J^\sharp/2^\kappa J$, where $J^\sharp$ is the dual lattice. The subgroup is hidden by a ``class state'', a Gaussian-weighted superposition over the bases of $J^\sharp$. Generators of $H$ are obtained by subgroup-state conversion~\cite{imran_zero_2024}, which combines states by linear algebra over $\mathbb{F}_2$, in close analogy to Kuperberg's sieve~\cite{kuperberg_subexponential_2005,imran_zero_2024}: 
In each of the $\kappa-1$ levels of a central series of $\Gamma$, about $w\approx r^2$ states that hide $H$ modulo one level are combined into a single state that hides $H$ modulo the next. A single run thus consumes of the order of $w^{\kappa-1}$ class-state copies. The modulus must satisfy $2^\kappa\geq8R$, where $R$ bounds the squared norm of a known set of short dual vectors. For the lattices of the Gaussian sampler, $R=\max(R_1^2,\min(1/\tau,10m))\leq144m^2$ with $R_1=12m$ (Theorem~38.3 of Ref.~\cite{anthropic_galactic_2026}). Hence, we use $R=144m^2$, yielding $\kappa=\lceil\log_2(1152\,m^2)\rceil\approx2\log_2m+10$ such that the copy number scales quasi-polynomially, as $2^{O(\log^2m)}$. Through Regev's quantum step~\cite{regev_lattices_2009}, the decoder yields a discrete Gaussian sampler, the subroutine of all module-lattice results of Ref.~\cite{anthropic_galactic_2026}.

The construction of Part~5 of Ref.~\cite{anthropic_galactic_2026} (Theorem~32.16 therein) prepares, per computation of the hidden subgroup,
\begin{equation}
N_c(m)\approx2\bar\mu\,(r^2+1)^{\kappa-2},\qquad \kappa=\lceil\log_2 8R\rceil,
\label{eq:copies}
\end{equation}
copies, with $\bar\mu\approx r^2$, i.e.\ fewer than the construction of Part~1 (Theorem~5.2 therein). The factor~2 stems from the lifting algorithm (Appendix~\ref{app:counts}). The copies are prepared independently: each preparation circuit is applied to fresh qubits, one after the other, and the proof of Theorem~32.16 uses the tensor product of their results, such that the copies are in a product state until they are combined. A variant that treats two bits per conversion (Theorem~37.13 therein) is cheaper only for Gram matrices of low rank modulo~2, as for the forms used by the Gaussian sampler, but not for rotations of $\mathbb{Z}^m$, the problem we compare with below (Sec.~31.5 therein). We therefore use Eq.~(\ref{eq:copies}) for this comparison. With the parameters of Table~\ref{tab:params}, it reproduces the values stated in Ref.~\cite{anthropic_galactic_2026} at $m=1024$, about $2^{601}$ for Part~5 (Sec.~31.5 therein) and $2^{840}$ for Part~1 (Sec.~8 therein), to within $0.1$ in the exponent. $N_c$ is, in fact, a lower bound for the total cost, as it neglects at least about $2^{39}$ executions of the decoding circuit per halving of the norm of the dual vectors at $m=1024$ (Sec.~8 of Ref.~\cite{anthropic_galactic_2026}), nor the number of halvings. Thus, strictly speaking, the limits provided here are for a single hidden-subgroup computation, not the entire algorithm.

\textit{Initialization.}---Every qubit of the algorithm starts in $\ket{0}$. In Part~5, the decoder of Ref.~\cite{anthropic_galactic_2026} uses a polynomial number of physical qubits only if qubits that are no longer in use are measured, reset to $\ket{0}$ and used again; the reset is not among its elementary operations (Definition~32.1 therein). Per computation of the hidden subgroup at $m=1024$, about $2^{627}$ qubits are initialized (Table~\ref{tab:registers}). Initialization has an unavoidable thermodynamic cost~\cite{landauer_irreversibility_1961,bennett_thermodynamics_1982,taranto_landauer_2023,meier_energy_2025}: resetting a qubit, or a measured classical bit, of unknown value is an erasure, which dissipates at least $k_BT\ln2$ into a bath at temperature $T$~\cite{landauer_irreversibility_1961,bennett_thermodynamics_1982}, and preparing a pure state from a thermal one costs at least this Landauer bound, with diverging resources for perfect preparation~\cite{taranto_landauer_2023}. Alternatively, a qubit can be initialized passively, by thermalization, if its energy gap $\hbar\omega$ is large enough for all qubits to be prepared correctly. Its operation then requires work on the scale of this gap, and the registers held at the same time store an energy of at least $k_BT\ln2$ per bit of their entropy (Appendix~\ref{app:energy}). Either way, for initialization and subsequent operation, each qubit requires at least $k_BT\ln2$ of work.

\textit{Consumed registers.}---The registers consumed by the conversion carry entropy. After the embedding of a copy into the regular representation of $\Gamma$, its register purifies the state that the algorithm continues to use (Lemma~32.11 of Ref.~\cite{anthropic_galactic_2026}). Its reduced state is an equal mixture over the cosets of the hidden subgroup, with an entropy of about $\log_2[\Gamma:H]\approx r^2(\kappa-1)$~bits. As the copies are prepared independently, these entropies add to $S\approx N_cr^2(\kappa-1)$, about $2^{626}$~bits at $m=1024$ (Appendix~\ref{app:registers}). These registers cannot be returned to $\ket{0}$ early by uncomputation: the dependency vectors of each conversion are computed into fresh qubits (Proposition~32.9 therein), the embedding registers purify the retained state, and the lists of the lifting algorithm are not uncomputed (Proposition~32.15 therein). Uncomputing a register before the end would undo the conversion it took part in, and, due to the no-cloning theorem, intermediate states cannot be copied for later uncomputation, in contrast to reversible pebbling of classical computations~\cite{bennett_time_1989} and in line with the space or time blow-up generally required to remove intermediate measurements~\cite{zhandry_space_2024}. Hence, the consumed registers are either reset, i.e.\ erased, as in Part~5, or kept until the computation is reversed as a whole, the natural mode of Part~1. Where they are measured, their outcomes are classical random bits, which again must be either erased or kept.

\textit{Thermodynamic limits.}---Erasing the entropy $S$, or initializing and operating at least $S$ qubits, requires at least $Sk_BT\ln2$ of work. For the cosmic microwave background at its present temperature of $2.725$~K, likely the coldest bath accessible in practice, the energy $W_c$ of all matter within the cosmic event horizon (see below) pays for $2^{306.4}$~bits, which is exceeded from $m\approx86$ (Table~\ref{tab:bounds}), where the classical heuristic discussed below needs about $2^{13}$ operations. A more fundamental limit is set by the temperature of the cosmic event horizon of the late, dark-energy-dominated universe, $T_{\rm dS}=\hbar H_\Lambda/2\pi k_B\approx2.2\times10^{-30}$~K, with its Hubble rate $H_\Lambda$~\cite{gibbons_cosmological_1977}. It is unclear how this horizon could serve as a cold bath for a computation, but it bounds the budget to $2^{406.4}$~bits, exceeded from $m\approx208$. Kept registers, in turn, require a memory of more than $S$ bits, which exceeds the horizon entropy of $2^{407.5}$~bits~\cite{gibbons_cosmological_1977} from $m\approx212$, consistent with the finite information-processing capacity of an accelerating universe~\cite{krauss_universal_2004}. Both bounds reflect the thermodynamics of the same horizon and differ by about a factor of two. Therefore, the algorithm as published is thermodynamically impossible to execute within $10^{14}$~years from $m\approx210$, whether its registers are erased or kept, where the classical heuristic needs about $2^{31}$ operations.

\textit{Speed limit.}---A further limit applies to the preparation of the class states. We consider an autonomous, closed quantum computer powered by work $W$ and running for a time $t$~\cite{riedinger_thermodynamic_2026}. 
This construction takes into account work associated with the control of the computer, which may otherwise be neglected. In a closed system, the Hamiltonian is time-independent and all of its moments are conserved. Hence, preparing a state requires work equivalent to at least its highest occupied energy, $W\geq E_{\max}$, measured relative to its lowest occupied state. 

Here, we apply this bound to each subsystem that prepares a class state, i.e., the register together with the control that drives it, which we assume to be bounded and not to interact with the rest of the computer during the preparation. 
We note that the work required by one computation can in principle be recovered after the computation, i.e.\ it is irrelevant whether all operations happen in parallel (such that the work cannot be shared, but the process is allowed more time), or sequentially (the work can be recovered and reused, but each process needs to finish substantially faster), and thus we discuss the bound in terms of action.
Of the two speed limits, the Mandelstam--Tamm bound~\cite{mandelstam_uncertainty_1945} is the stricter one here, compared with the Margolus--Levitin bound~\cite{margolus_maximum_1998}, as the energy spread is at most half the spectral width of the state, $\Delta E\leq(E_{\max}-E_{\min})/2$~\cite{popoviciu_sur_1935,ness_quantum_2022}. Hence, an orthogonal evolution requires $Wt\geq\pi\hbar$, twice the action that the Margolus--Levitin bound gives for $E\leq W$, and the same argument bounds transitions between arbitrary states (Appendix~\ref{app:speedlimit}). In Ref.~\cite{anthropic_galactic_2026}, each class-state copy is prepared by its own circuit on a fresh register, from $\ket{0}$ into the class state. The two are orthogonal, as every basis state of the class state encodes a positive-definite Gram matrix and a matrix in Hermite normal form with positive pivots, i.e., a nonzero string, up to the preparation error bounded in Ref.~\cite{anthropic_galactic_2026}. Each preparation therefore requires an action of at least $\pi\hbar$. The same holds exactly for the nonzero dependency register of each conversion, and up to corrections exponentially small in $r^2$ for the other fresh registers (Appendices~\ref{app:registers} and \ref{app:speedlimit}). The action bound shows that parallel preparation does not reduce the total action, as the highest occupied energies of independently driven subsystems add (Appendix~\ref{app:speedlimit}). Hence, running the algorithm as published, with each class state prepared by its own bounded subsystem, within a time $t$ requires the work
\begin{equation}
W\geq\frac{\pi\hbar N_c}{t}.
\label{eq:work}
\end{equation}
A single \textit{collective} operation could, in principle, prepare all class states at once with an action independent of $N_c$, but this requires an inseparable Hamiltonian that acts on all registers. It is unclear how, or whether, such an operation could be implemented, in particular without yielding entangled class states that are unsuitable for the conversion. Further, this does not circumvent the memory bound above, as it would still require all registers at once (Appendix~\ref{app:collective}).

For the largest conceivable resources for a cryptographic task, we take, as in Ref.~\cite{riedinger_thermodynamic_2026}, all baryonic and dark matter inside the cosmic event horizon, converted into $W_c=4.62\times10^{69}$~J using the cosmological parameters of Ref.~\cite{planck_2018_2020}. This assumes the complete conversion of rest mass into energy above the ground state and is thus an upper bound. We fix the runtime to $t=10^{14}$~years, until star formation is expected to cease (see Ref.~\cite{riedinger_thermodynamic_2026} for this choice), which yields a cosmic budget of $W_ct/\pi\hbar=2^{414.1}$ orthogonal steps, i.e.\ elementary operations in the sense of Ref.~\cite{lloyd_ultimate_2000}. Realistic implementations also require error correction, which is irreversible and thus subject to Landauer's bound~\cite{landauer_irreversibility_1961,riedinger_thermodynamic_2026}, but has no fundamental lower bound on its amount, and is thus neglected here.

\textit{Results.}---Figure~\ref{fig:cost}(a) compares $N_c(m)$ with the cosmic budget and with known algorithms for the problem that the decoder solves directly, finding an orthonormal basis of a rotated $\mathbb{Z}^m$~\cite{anthropic_galactic_2026}. The copy number exceeds the budget from $m=246$, shortly after $\kappa$ increases from 26 to 27 at $m=242$, which raises the cost by a factor of $2^{16}$ to just below the budget. There, the best known classical algorithm needs about $2^{36}$ operations to leading order. Its running time $2^{0.146m}$ follows from lattice sieving in time $2^{0.292\beta}$~\cite{becker_new_2016} with block size $\beta\approx m/2$, which suffices for rotations of $\mathbb{Z}^m$~\cite{ducas_provable_2023}, and stays within the budget up to $m\approx2840$. The quasi-polynomial algorithm becomes faster than this classical heuristic only at $m\approx6000$, with $N_c\approx2^{880}$, and faster than the quantum algorithm, $2^{0.1235m}$, at $m\approx7300$, with $N_c\approx2^{899}$. By Eq.~(\ref{eq:work}), executing it at $m\approx6000$ within $10^{14}$~years requires $10^{210}$~J of work, $10^{140}$ times $W_c$. The thermodynamic limits are reached even earlier (Table~\ref{tab:bounds}). Hence, the algorithm can only be run for parameters where known algorithms need fewer than about $2^{31}$ operations. Conversely, no lattice rank is both executable within $10^{14}$~years and advantageous. Speeding up does not help, as a shorter runtime increases the required work beyond $W_c$, and slowing down would exceed the runtime we grant.

\textit{Robustness.}---The copy number is dominated by the $\kappa-1\approx2\log_2m+9$ levels, each of which multiplies the cost by about $m^2$. Reducing the number of levels, or the number of states combined per level, would lower the cost, just as improved sieving~\cite{becker_new_2016,chailloux_lattice_2021} has lowered the cost of lattice reduction. While the algorithm presented in~\cite{anthropic_galactic_2026} fixes the number of levels, we use it as a proxy for potential future improvements.
To estimate the margin, we ask how many levels a construction with otherwise the same structure could have such that some rank is both within a budget and faster than $2^{0.146m}$ [Fig.~\ref{fig:cost}(b)]. For the Landauer bound at $T_{\rm dS}$ and for the horizon memory, at most 16 levels are allowed, at $m\approx2500$, where the published construction has 32, i.e., the number of levels would have to be halved. At $2.7$~K, at most 12 levels are allowed, at $m\approx1800$, where it has 31, a factor of 2.6. Even the speed limit requires a reduction from 33 to 18 levels, at $m\approx2840$, by a factor of 1.8. Therefore, the gap between the algorithm and an executable advantage is not a matter of constant factors, but requires a structurally different construction.

The gap is wider for Module-LWE. For ML-KEM-512, the algorithms of Ref.~\cite{anthropic_galactic_2026} call the Gaussian sampler on lattices of rank $m^\ast>n^{52k^2}=2^{10400}$, where $n=256$ is the ring degree and $k=5$ the module rank of the embedding lattice. A single sampler call on such a lattice requires $N_c\approx2^{2.2\times10^8}$ copies (Appendix~\ref{app:counts}), and thus $10^{6.5\times10^{7}}$~J of work within $10^{14}$~years.

\textit{Limitations.}---Two caveats apply. First, our bounds concern the algorithm as published in Ref.~\cite{anthropic_galactic_2026} (manuscript of November 30, 2026). The thermodynamic limits rest on the number of initialized qubits, the absence of early uncomputation in this construction, and the speed limit additionally rests on the independent preparation of the class states by bounded subsystems. A collective, entangling preparation of many class states could circumvent the speed limit, but would constitute a different algorithm (Appendix~\ref{app:collective}).

Second, our result is not a security bound for ML-KEM. Practical attacks rely on lattice reduction with sieving, with heuristic running times $2^{0.292\beta}$ classically~\cite{becker_new_2016} and $2^{0.257\beta}$ quantumly~\cite{chailloux_lattice_2021} for block size $\beta$, or $2^{0.2469\beta}$ with quantum random access to classical memory, as quoted in Ref.~\cite{anthropic_galactic_2026}. For ML-KEM-512 this corresponds to about $2^{118}$ in the core-SVP model~\cite{avanzi_crystals_2021}, well within the cosmic budget. The quasi-polynomial algorithm does not add to these threats in practice. Its asymptotic results, in particular that module structure over power-of-two cyclotomic rings can be exploited in quasi-polynomial time, are unaffected.

In summary, the quasi-polynomial lattice algorithm as published in Ref.~\cite{anthropic_galactic_2026} cannot be executed in our universe within $10^{14}$~years at any lattice rank where it outperforms known algorithms. Initializing and operating its qubits requires at least $k_BT\ln2$ each, and the entropy of its consumed registers can neither be erased within the energy budget, from $m\approx86$ at the temperature of the cosmic microwave background and from $m\approx208$ at the de~Sitter temperature, nor held within the horizon entropy, from $m\approx212$. For independent preparation of its class states, as published, a quantum speed limit is exceeded from $m=246$, and by a factor of $2^{466}$ at $m\approx6000$, where the algorithm first becomes advantageous. Opening an executable and advantageous window would require at least halving the number of levels of its central series. Its cost is therefore not only galactic, but beyond cosmological. An implementation-agnostic work--time bound, analogous to that for quantum search~\cite{riedinger_thermodynamic_2026}, remains open.

\begin{acknowledgments}
R.~R. acknowledges support from the Cluster of Excellence ``Advanced Imaging of Matter'' of the Deutsche Forschungsgemeinschaft (DFG), EXC 2056, project ID 390715994, and from the Bundesministerium f\"ur Forschung, Technologie und Raumfahrt (BMFTR), project IonLinQ, 13N17230, Quantum Futur III. The project is co-financed by the ERDF of the European Union and by the ``Fonds of the Hamburg Ministry of Science, Research, Equalities and Districts (BWFGB)''.

\textit{AI use statement}: LLMs were used during research and drafting of the manuscript. Claude Opus was used to support understanding the algorithm, perform literature research, draft and review the manuscript, and write and debug code. Ref. \cite{oh2026scienceslopbenchmarkingmitigating} was used to improve initial drafts.
\end{acknowledgments}

\appendix
\section{Copy counts}
\label{app:counts}
All counts refer to one computation of the hidden subgroup for an integral lattice $J$ of rank $r=m+1$, given dual vectors of squared norm at most $R$; item numbers refer to Ref.~\cite{anthropic_galactic_2026}, and $\log=\log_2$. The lifting algorithm executes the preparation circuit $U_i$ of level $i$, which contains $w^{\kappa-1-i}$ copies, $n_i$ times, such that $N_c=\sum_i n_i\,w^{\kappa-1-i}$ (Table~\ref{tab:params}).

\begin{table}[h]
\caption{Parameters of the copy counts (Tables~5.1 and 36.1, Algorithms~4.10 and 32.14, Proposition~32.15 of Ref.~\cite{anthropic_galactic_2026}).}
\label{tab:params}
\begin{ruledtabular}
\begin{tabular}{@{}lcc@{}}
 & Part~1, Thm.~5.2 & Part~5, Thm.~32.16\\
\hline
$R$ & $145m^2$ & $144m^2$\\
$\kappa$ & $\lceil\log32\lambda^2R\rceil$ & $\max(7,\lceil\log8R\rceil)$\\
$w$ & $r^2+1$ & $r^2+1$\\
$\mu$, $\bar\mu$ & $r^2+\lceil\log16\kappa(r{+}1)\rceil$ & $r^2+\lceil\log16\ell(1{+}\ell r^2)\rceil$\\
$n_1$ & $\mu$ & $\bar\mu$\\
$n_{i\geq2}$ & $r\mu$ & $\bar\mu\,(1+(i-1)r^2)$\\
$N_c$ & $\approx\mu w^{\kappa-2}$ & $\approx2\bar\mu w^{\kappa-2}$\\
$N_c$ at $m=1024$ & $2^{840.1}$ & $2^{601.1}$\\
\end{tabular}
\end{ruledtabular}
\end{table}
Here $\lambda=\lceil\log4rR\rceil$ and $\ell=\kappa-1$. In the variant of Theorem~37.13, an execution of $U_1$ contains $2(r^2+1)^8w_W^{\lfloor(\kappa-5)/2\rfloor}$ copies instead of $w^{\kappa-2}$, with $w_W=6\mu_c+2\mu_b^2+(2d+4)\mu_b+6d$, $d=29\lambda^2$, $\mu_b=k_0(2r-k_0)$, $\mu_c=r^2-\mu_b$, and $k_0=\dim(J+2J^\sharp)/2J^\sharp$ (Definition~37.1, Lemma~37.2). For the forms $2b$ of the sampler, $k_0\leq2$, which gives $2^{554}$ at $m=1024$ and $\log N_c\approx2.2\times10^8$ for the ML-KEM-512 sampler ($m^\ast=2^{10400}$, leading terms). For rotations of $\mathbb{Z}^m$, $k_0\approx r$, and the variant costs more than Eq.~(\ref{eq:copies}). The code that evaluates these counts and generates Fig.~\ref{fig:cost} is provided with this manuscript.

\section{Registers, measurements and orthogonal evolutions}
\label{app:registers}
Table~\ref{tab:registers} lists the qubits that are initialized, reset and measured, and the fresh registers that evolve into (nearly) orthogonal states. About $N_c/r^2$ conversion nodes each combine $w$ states. Each node input receives a label register of $r^2$ qubits and each node a dependency register $y$ of $w$ qubits (Construction~4.3 and Proposition~32.9 of Ref.~\cite{anthropic_galactic_2026}). In Part~5, each copy and each node output is embedded with a fresh group register of $n_\Gamma=(\kappa-1)r^2$ qubits (Lemma~32.11 therein). For Fourier sampling of the root states, a fresh register of $r^2$ or $r^2+1$ qubits is subjected to Hadamard gates and measured. The class-state register has at least $r^2\kappa$ qubits, the size of its entry $B\bmod2^\kappa J$. The register of Gaussian samples and the arithmetic ancillas of the preparation are returned to $\ket{0}$ coherently (Proposition~3.8 therein), and are not counted.

\textit{Orthogonality.} The class-state register and the dependency register ($y\neq0$) are orthogonal to $\ket{0}$. Labels are uniformly distributed over a subspace of $\mathbb{F}_2^{r^2}$ of codimension at most $r$, which leaves an amplitude of at most $2^{-(r^2-r)/2}$ at $\ket{0}$. After the Hadamard gates, the group and Fourier registers are uniform superpositions with amplitudes $2^{-n_\Gamma/2}$ and $2^{-r^2/2}$ at $\ket{0}$. For such nearly orthogonal targets, the minimal evolution time approaches that of orthogonal evolution~\cite{giovannetti_quantum_2003}, with the explicit correction of Appendix~\ref{app:speedlimit}. The speed limit is dominated by the $N_c$ class-state preparations.

\textit{Resets.} In Part~1, all registers are held until the end. In Part~5, every qubit no longer in use is measured and reset (Definition~32.1 of Ref.~\cite{anthropic_galactic_2026}); Table~\ref{tab:registers} gives totals over all uses, i.e., physical qubits times their resets. The erased entropy $S$ is close to the number of resets, as the class-state registers are nearly maximally mixed, and the entropies of different copies add. The reset of the negligible number of measured classical bits is not counted.

\begin{table*}[t]
\caption{Counts per computation of the hidden subgroup in Ref.~\cite{anthropic_galactic_2026}, with expressions as functions of $r=m+1$ and $\kappa$ (Appendix~\ref{app:counts}) and values for $m=1024$. Qubit counts that depend on the encoding are lower bounds.}
\label{tab:registers}
\begin{ruledtabular}
\begin{tabular}{lcccc}
 & Part~1 (Theorem~5.2) & $m=1024$ & Part~5 (Theorem~32.16) & $m=1024$\\
\hline
Levels $\kappa$ & $\lceil\log32\lambda^2R\rceil$ & $43$ & $\lceil\log8R\rceil$ & $31$\\
Copies $N_c$ & $\approx\mu w^{\kappa-2}$ & $2^{840.1}$ & $\approx2\bar\mu w^{\kappa-2}$ & $2^{601.1}$\\
Conversion nodes & $\approx N_c/r^2$ & $2^{820.1}$ & $\approx N_c/r^2$ & $2^{581.1}$\\
Fourier samplings & $\mu(1+r(\kappa-2))$ & $2^{35.4}$ & $\bar\mu\sum_i(1+(i-1)r^2)$ & $2^{48.8}$\\
Qubits initialized & $\approx N_cr^2(\kappa+1)$ & $2^{865.6}$ & $\approx2N_cr^2\kappa$ & $2^{627.0}$\\
Qubits held at once & all & $2^{865.6}$ & $\mathrm{poly}(\beta)$ & --\\
Qubit resets & $0$ & $0$ & all initialized & $2^{627.0}$\\
Entropy of consumed registers & -- & -- & $\approx N_cr^2(\kappa-1)$ & $2^{626.0}$\\
Qubits measured & $\mu[r^2+r(\kappa-2)(r^2+1)]$ & $2^{55.4}$ & $(r^2+1)\times$ samplings & $2^{68.8}$\\
Orthogonal: class state, $y$ & $N_c$, nodes & $2^{840.1}$, $2^{820.1}$ & $N_c$, nodes & $2^{601.1}$, $2^{581.1}$\\
Nearly orthogonal: labels & $\approx N_c$ & $2^{840.1}$ & $\approx N_c$ & $2^{601.1}$\\
Nearly orthogonal: group registers & -- & -- & $\approx N_c$ & $2^{601.1}$\\
\end{tabular}
\end{ruledtabular}
\end{table*}

\section{Energy held by kept registers}
\label{app:energy}
Consider a qubit with energy gap $\hbar\omega$, initialized by thermalization with a bath at temperature $T$. Its excited-state population is $\varepsilon=1/(1+e^{\hbar\omega/k_BT})$. If the gap is small, $\hbar\omega\lesssim k_BT$, the thermal state is mixed, and preparing $\ket{0}$ is an erasure that dissipates at least about $k_BT\ln2$~\cite{landauer_irreversibility_1961,bennett_thermodynamics_1982}. If the gap is large, initialization is nearly free, but its errors are not corrected, as we neglect error correction. We require all $N_q$ initialized qubits to be correct with a probability of order one, i.e., a total error probability $N_q\varepsilon\lesssim1$, which implies $\hbar\omega\gtrsim k_BT\ln N_q$. A larger tolerance would require error correction, whose syndrome bits must again be erased~\cite{landauer_irreversibility_1961,bennett_thermodynamics_1982}; a smaller gap turns initialization into an erasure. Perfect initialization, $\varepsilon\to0$, would require diverging resources~\cite{taranto_landauer_2023}.

Before the computation is reversed, the consumed registers are entangled with the retained ones. A register of $n$ qubits with reduced-state entropy $s$ holds at least the mean energy of the Gibbs state of equal entropy, in which each qubit is excited with a probability $p$, where $n\,h(p)=s$ with the binary entropy $h$. As $h(p)\leq p\log_2(e/p)$, its energy is $np\hbar\omega\geq s\hbar\omega/\log_2(e/p)$. For the class-state registers, $s/n$ is bounded below by the inverse of a polynomial in the input length, such that $\log_2(e/p)$ is at most logarithmic in the input length and thus small compared with $\log_2N_q\approx600$. With $\hbar\omega\gtrsim k_BT\ln N_q$, each register then holds at least $s\,k_BT\ln2\cdot\log_2N_q/\log_2(e/p)\geq s\,k_BT\ln2$. All registers are occupied at the same time, so their energies add to at least about $Sk_BT\ln2$, which must be supplied from $W_c$. This yields the budgets of Table~\ref{tab:bounds}, with the temperature of the initialization bath in place of that of the erasure bath.

\section{Work--time bound for arbitrary transitions}
\label{app:speedlimit}
Here, we derive the speed limit of Eq.~(\ref{eq:work}) for transitions between arbitrary states in terms of the work $W$ of Ref.~\cite{riedinger_thermodynamic_2026}, which also yields explicit corrections for the nearly orthogonal registers of Appendix~\ref{app:registers}.

\textit{Rate bound.} Consider a subsystem with a time-independent Hamiltonian $H$, e.g.\ a register together with the control that drives it, in a pure state $\ket{\psi(t)}$, and an orthogonal projector $P=P^\dagger=P^2$ onto the target subspace, e.g.\ onto the class state in a given register. The probability $p=\braket{\psi|P|\psi}$ changes at the rate $\hbar\dot p=i\braket{\psi|[H,P]|\psi}$. As in the derivation of the Mandelstam--Tamm bound~\cite{mandelstam_uncertainty_1945}, the Robertson inequality gives $|\dot p|\leq2\Delta E\,\Delta P/\hbar$. As $P$ is a projector, $\braket{\psi|P^2|\psi}=p$, and its uncertainty is that of a two-outcome measurement, $\Delta P^2=p-p^2=p(1-p)$. Hence, $|\dot p|\leq2\Delta E\sqrt{p(1-p)}/\hbar$. The energy spread is bounded by the spectral width of the state, $\Delta E\leq\hbar\Omega/2$, where $\hbar\Omega=E_{\max}-E_{\min}$ is the difference between the highest and lowest occupied eigenenergies~\cite{popoviciu_sur_1935,ness_quantum_2022}. Hence,
\begin{equation}
|\dot p|\leq\Omega\sqrt{p(1-p)},
\label{eq:rate}
\end{equation}
which is tight for a balanced superposition of two eigenstates. With $\theta=\arcsin\sqrt p$, Eq.~(\ref{eq:rate}) reads $|\dot\theta|\leq\Omega/2$, and thus $|\arcsin\sqrt{p(t)}-\arcsin\sqrt{p(0)}|\leq\Omega t/2$. For orthogonal evolution, $p:0\to1$, this is the bandwidth speed limit $t\geq\pi/\Omega$~\cite{ness_quantum_2022}.

\textit{Work.} In an autonomous computer that starts at zero temperature, the work required to prepare a state is at least the energy $\hbar\omega_M$ of its highest occupied eigenstate, measured from the ground state, due to the conservation of all energy moments~\cite{riedinger_thermodynamic_2026}. Here, the bound refers to the Hamiltonian of the subsystem that carries out the preparation, including the control that drives it; with interactions to the rest of the computer, subsystem energies are not conserved, and the bound applies only to the closed system as a whole, hence our assumption of bounded, non-interacting preparation subsystems. Hence, $\hbar\Omega\leq W$. A preparation that starts with $p(0)\leq\epsilon^2$ and ends with $p\geq1-\delta$ thus requires
\begin{equation}
Wt\geq\pi\hbar\,(1-\epsilon-\sqrt\delta),
\label{eq:wt}
\end{equation}
where we used $\arcsin x\leq\pi x/2$ for $0\leq x\leq1$. For the label registers, $\epsilon\leq2^{-(r^2-r)/2}$, and the correction is negligible. Per preparation, Eq.~(\ref{eq:wt}) is stronger than the Margolus--Levitin bound $Et\geq\pi\hbar/2$ with $E\leq W$ by a factor of two, as the spectral width rather than the mean energy enters, and both are bounded by $W$.

\textit{Many preparations.} As $H$ is time independent, the spectral width $\Omega_k$ of each subsystem is conserved, and preparations carried out one after the other by the same subsystem add up in time. For independently driven subsystems, which remain in a product state, the highest occupied energies add, $W\geq\sum_k\hbar\Omega_k$. Summing over all subsystems and preparations yields
\begin{equation}
W\geq\frac{\pi\hbar N_c}{t}\,(1-\epsilon-\sqrt\delta),
\label{eq:workW}
\end{equation}
which reduces to Eq.~(\ref{eq:work}) for $\epsilon,\delta\to0$. The highest occupied energies add only for product states, and mean energies only for non-interacting Hamiltonians, $H=\sum_kH_k$. Both hold for independent preparation by separate bounded subsystems, as assumed here. A collective preparation by an inseparable Hamiltonian is discussed in Appendix~\ref{app:collective}.

\textit{Common spectral support.} For a rank-one projector $P=\ket{\phi}\bra{\phi}$ onto a target state $\ket{\phi}$, Eq.~(\ref{eq:rate}) can be sharpened. Only eigenenergies $E$ with $\braket{\psi|P_E|\phi}\neq0$ contribute to $\dot p$, where $P_E$ is the spectral projector of $H$. With $\hbar\Omega_S$ the width of this common support and $s=\sum_E|\braket{\psi|P_E|\phi}|\leq1$,
\begin{equation}
|\dot p|\leq\Omega_S\sqrt{p\,(s^2-p)}.
\label{eq:rateS}
\end{equation}
Both $\Omega_S\leq\Omega$ and $s$ are conserved, such that Eq.~(\ref{eq:rateS}) is never weaker than Eq.~(\ref{eq:rate}), and $p\leq s^2$ at all times. Equation~(\ref{eq:rateS}) also follows from the Bernstein--Szeg\H{o} inequality for the amplitude $\braket{\phi|\psi(t)}$, a function of exponential type $\Omega_S/2$, which even allows replacing $s$ by $\sup_t|\braket{\phi|\psi(t)}|$~\cite{ganzburg_note_2023}. Per orthogonal preparation, it yields the same bound as Eq.~(\ref{eq:wt}), as $\hbar\Omega_S\leq W$ as well.

\textit{Formal verification.} For rank-one targets, Eqs.~(\ref{eq:rate}) and (\ref{eq:rateS}), the comparison of their right-hand sides, and their time-integrated forms are formally verified in Lean~4 with Mathlib, using only the standard axioms. The verification covers only these inequalities for a given Hamiltonian and state; the physical inputs, i.e.\ $\Delta E\leq\hbar\Omega/2$, $W\geq E_{\max}$ and the additivity over subsystems, are not formalized. The code is provided with this manuscript.

\section{Collective preparation}
\label{app:collective}
Equation~(\ref{eq:work}) relies on the independent preparation of the class states. Without this assumption, a speed limit alone does not bound the work by $N_c$. Let $V$ be any unitary that maps the initial state of all $N_c$ registers to the joint target state, and let $H=i\hbar\log V/t$, with the principal branch of the logarithm. Then $e^{-iHt/\hbar}=V$, and all eigenvalues of $H$ lie within an interval of width $2\pi\hbar/t$, such that the spectral width, and thus the work required by Eq.~(\ref{eq:wt}), is at most $2\pi\hbar/t$, independent of $N_c$. This does not contradict Eq.~(\ref{eq:work}), as $H$ is inseparable: it couples all registers, and the highest occupied energy of the joint state is not the sum of those of the registers.

It is unclear how, or whether, such an operation could be implemented. Its Hamiltonian acts on all of the more than $S$ qubits at once, and a decomposition into bounded subsystems, e.g.\ into local gates, restores a number of orthogonal steps that grows with $N_c$. Moreover, a joint operation of this kind may prepare entangled class states. The subgroup-state conversion of Ref.~\cite{anthropic_galactic_2026}, like Kuperberg's sieve~\cite{kuperberg_subexponential_2005}, combines independent copies, and its analysis uses their tensor product; whether entangled copies are suitable for this reduction is an open question. Finally, a collective preparation requires all registers to exist at the same time, such that it remains subject to the memory and initialization bounds of the main text, which are exceeded from $m\approx212$ and $m\approx208$, respectively. Hence, even this construction does not yield an executable and advantageous window.

\bibliography{references}

\end{document}